\documentclass[11pt]{article}
\usepackage{graphicx} 
\usepackage[english]{babel}
\usepackage{csquotes}
\usepackage[margin=0.7in]{geometry}
\usepackage{amsmath, amsfonts, amsthm, MnSymbol, algorithm, algorithmic, graphicx, enumerate, mathtools, bm, bbm}
\usepackage{xcolor}
\usepackage{hyperref}
\hypersetup{colorlinks,allcolors=blue,breaklinks=true}
\usepackage{breakurl}
\usepackage[backend=bibtex, style=alphabetic, maxbibnames=99]{biblatex}

\definecolor{brickred}{rgb}{0.8, 0.25, 0.33}
\definecolor{forestgreen}{rgb}{0.13, 0.55, 0.13}
\definecolor{steelblue}{rgb}{0.27, 0.51, 0.71}

\theoremstyle{definition}
\newtheorem{definition}{Definition}[section]

\newtheorem{remark}[definition]{Remark}

\newtheorem{theorem}{Theorem}[section]

\newtheorem{lemma}[theorem]{Lemma}

\newcommand{\Q}{\mathbb{Q}}
\newcommand{\Z}{\mathbb{Z}}
\newcommand{\R}{\mathbb{R}}
\newcommand{\B}{\mathbb{B}}
\newcommand{\Bas}{\mathbf{B}}

\newcommand{\Lt}{\mathcal{L}}

\newcommand{\poly}{\texttt{poly}}

\newcommand{\abs}[1]{\left\lvert #1 \right\rvert}

\newcommand{\norm}[1]{\left\lVert #1 \right\rVert}

\DeclareMathOperator*{\argmin}{arg\,min}

\DeclarePairedDelimiter\floor{\lfloor}{\rfloor}
\DeclarePairedDelimiter\ceil{\lceil}{\rceil}

\DeclarePairedDelimiterX\braket[2]{\langle}{\rangle}{#1\,\delimsize\vert\,\mathopen{}#2}

\title{A simple deterministic single exponential algorithm for CVP over $\ell_p$ for $1<p<\infty$}
\author{
Shashwat Agrawal\\ Indian Institute of Technology Delhi  \\ \texttt{csz248012@iitd.ac.in} \and
Rajendra Kumar\\ Indian Institute of Technology Delhi  \\ \texttt{rajendra@cse.iitd.ac.in}}
\date{}

\begin{document}

\maketitle

\begin{abstract}
    We provide a deterministic single exponential algorithm for the exact closest vector problem over a $n$-rank lattice in $\R^m$ when the distance metric is any $\ell_p$ norm for $1<p<\infty$. Our algorithm is enumerative and improves its choice of the candidate closest vector in each iteration by searching over a sparse sublattice within a convex body using the sparsification technique of Dadush-Kun (SODA'13).
\end{abstract}

\section{Preliminaries}

Throughout, we use $\poly(\cdot)$ in complexity expressions to denote polynomial in the input size.

Let $\norm{\cdot}_p$ denote the $\ell_p$ norm. In this work, we are interested in solving the (exact) closest vector problem in $\ell_p$ norm. 

\begin{definition}
    (CVP in $\ell_p$ norm) Given a lattice basis (full column rank matrix) $\bm{B}\in \Q^{m\times n}$ and a target vector $\bm{t}\in\Q^m$, the closest vector problem asks to find $\bm{v} := \argmin_{\bm{x}\in\Z^n}{\norm{\bm{B}\bm{x}-\bm{t}}_p}$. 
\end{definition}

\begin{remark}
    In the above definition, we may assume without loss of generality that the lattice basis and target vector have integer entries, since we can scale them by a large enough integer to make the entries integers. This will not change the CVP solution.
\end{remark}

For sets $A,B\subseteq\R^n$, let $A+B = \{\bm{a}+\bm{b} : \bm{a}\in A, \bm{b}\in B\}$ denote their Minkowski sum. For a vector $\bm{x}\in\R^n$, we use shorthands $\bm{x}+A$ or $A+\bm{x}$ for the set $\{\bm{x}\}+A$. $\B_2^n$ denotes the n-dimensional Euclidean unit ball in $\R^n$. A convex body $K\subseteq\R^n$ is a compact, convex set. For a lattice $\Lt$ and convex body $K\subseteq \R^n$, let $G(K,\Lt)$ be the largest number of lattice points contained in any translate of $K$, that is $G(K,\Lt) := \max_{\bm{x}\in\R^n}\abs{\{(\bm{x}+K)\cap\Lt\}}$. For a convex body $K\subseteq\R^n$ containing $\bm0$ in its interior, and $\bm{x}\in\R^n$, we define $\norm{\bm{x}}_K := \inf\{s\geq 0 : \bm{x}\in sK\}$. Note that $\norm{\cdot}_K$ is a well-defined norm when $K$ is symmetric, i.e. $K=-K$. For a discrete set $A\subseteq\R^n$ and $\bm{x}\in\R^n$ we denote $\text{dist}_K(A,\bm{x}):=\min_{\bm{y}\in A}\{\norm{\bm{y}-\bm{x}}_K\}$.

We will use a bound on $G(K,\Lt)$ from \cite{Dadush}. 

\begin{lemma}\label{lem:bounding G}(Lemma 5.4.1 in \cite{Dadush})
    Let $K$ be a symmetric convex body and $\Lt$ be an $n$-dimensional lattice. Then for $d>0$, $G(dK,\Lt)\leq (2d+1)^n\abs{K\cap\Lt}$.
\end{lemma}

Our algorithm will make use of a lattice point enumeration algorithm by Dadush, Peikert and Vempala \cite{DPV,Dadush} and a lattice sparsification algorithm by Dadush and Kun \cite{DK} as black boxes. In both of these algorithms, access to a convex body $K$ through a \emph{weak membership}\footnote{a weak membership oracle of $K$ with parameter $\varepsilon$ is defined as a function which accepts $\bm{w}$ satisfying $\bm{w}+\varepsilon\B_2^n\subseteq K$ and rejects $\bm{w}$ satisfying $\bm{w}\notin K+\varepsilon\B_2^n$.} oracle suffices. In our context, it is possible to efficiently check exact membership in the convex body we consider, so for simplicity, we state their results assuming exact membership oracle access to the convex body.

\begin{theorem}\label{thm:lattice enumeration}(Theorem 5.2.6 in \cite{Dadush})
    Let $K$ be a convex body whose description is given as $L_K$ bits such that we can check membership in $K$ in $\poly(L_K)$ time. Let $\Lt\subseteq\R^n$ be an $n$-dimensional lattice with basis $\Bas\in\Q^{n\times n}$ and let $\delta>0$. Then there is a deterministic algorithm that on inputs $K,\Bas,\delta$ outputs a set $S$ satisfying
    $$K\cap\Lt \subseteq S \subseteq (K+\delta\B_2^n)\cap\Lt$$
    in $G(K,\Lt)\cdotp 2^{O(n)}\poly(\cdot)$ time using $2^n\poly(\cdot)$ space.
\end{theorem} 

Dadush and Kun \cite{DK} give a deterministic algorithm to produce a sparse sublattice $\Lt'$ of $\Lt$ such that the distance of any point $\bm{t}\in\R^n$ to $\Lt'$ is not much larger than its distance to $\Lt$, and at the same time the number of lattice points of $\Lt'$ closest to $\bm{t}$ is appropriately bounded. Their result holds for \emph{near}-symmetric convex bodies\footnote{for $\gamma\in(0,1]$, a convex body is $\gamma$-symmetric if $\text{vol}(K\cap -K)\geq \gamma^n\text{vol}(K)$}; we state their result assuming symmetric convex bodies which suffices for our purpose.

\begin{theorem}\label{thm:lattice sparsification}(Theorem 3.2 of \cite{DK})
Let $\Lt\subset\R^n$ be a lattice given by a full-rank rational basis. Let $K$ be a symmetric convex body whose description is given as $L_K$ bits such that we can check membership in $K$ in $\poly(L_K)$ time. For rational $\eta>0$, there exists a deterministic algorithm which returns a full-rank sublattice $\Lt'\subseteq \Lt$ satisfying
\begin{itemize}
    \item For all $\bm{x}\in\R^n$, $\text{dist}_K(\Lt',\bm{x})\le \text{dist}_K(\Lt,\bm{x})+\eta$
    \item $G(\eta K,\Lt')\le 2^{O(n)}$
\end{itemize}

The algorithm takes $2^{O(n)}\poly(\cdot)$ time and $2^n\poly(\cdot)$ space.

\end{theorem}

\section{The Algorithm}

Let $1<p<\infty$ be a fixed constant. For a CVP instance $(\bm{B},\bm{t})\in\Z^{m\times n}\times\Z^m$, let $F : \R^n \to \R_{\geq 0}$ be the function
\begin{align*}
    F(\bm{y}) := \norm{\bm{B}\bm{y}-\bm{t}}_p^p = \sum_{i=1}^m{\abs{\left(\bm{B}\bm{y}-\bm{t}\right)_i}}^p 
\end{align*}
Note that a CVP solution minimizes $F$ over $\Z^n$.  

\subsection{Main Algorithm}

We now present Algorithm~\ref{alg:CVP} to minimize $F$ over $\Z^n$. At a high level, the algorithm searches for the minimizer over each coset of $2\Z^n$ (i.e., over $\bm{c}+2\Z^n$ for each $\bm{c}\in\{0,1\}^n$). Over a coset, the algorithm iteratively obtains vectors with shorter and shorter values of $F$ by using a subroutine $\texttt{IMPROVE}$. 

\begin{algorithm}[H]
\begin{algorithmic}[1]
\label{alg:CVP}
\caption{Algorithm for CVP in $\ell_p$ norm}
    \STATE $\bm{x}_\text{best}\gets\bm{0}$
    \FOR{$\bm{c}\in\{0,1\}^n$}
        \STATE $\bm{x}\gets\bm{c}$
        \STATE $\Delta\gets F(\bm{c})$
        \WHILE{$\Delta\geq 1$}
            \STATE $\bm{x}\gets\texttt{IMPROVE}(\bm{x},\Delta)$
            \STATE $\Delta\gets \Delta/2$
        \ENDWHILE
        \IF{$F(\bm{x}_\text{best})>F(\bm{x})$}
            \STATE $\bm{x}_\text{best}\gets\bm{x}$
        \ENDIF
    \ENDFOR
    \RETURN $\bm{x_\text{best}}$
\end{algorithmic}
\end{algorithm}

For a fixed coset $\bm{c}+2\Z^n$, at each iteration, it is supposed to maintain the following invariant:

\begin{center}
    If $\bm{v}$ is a minimizer of $F$ over $\Z^n$, and $\bm{x}\equiv\bm{v}+2\Z^n$, then $F(\bm{x})-F(\bm{v})\leq \Delta$.
\end{center}

Initially, $\Delta = F(\bm{c}) \geq F(\bm{c})-F(\bm{v})$ so the invariant holds. In order for the invariant to hold after each iteration, $\texttt{IMPROVE}(\bm{x},\Delta)$ needs to ensure that its output vector $\bm{x}'$ satisfies $F(\bm{x}')-F(\bm{v})\leq \Delta/2$.

Finally, $\bm{B}, \bm{t}$ have integer entries and $p>1$, so any two $\bm{x},\bm{x}'\in\Z^n$ with distinct values of $F$ satisfy $\abs{F(\bm{x})-F(\bm{x}')}\geq 1$. Thus, if $\Delta<1$ and $\bm{v}$ lies in the current coset, $\bm{x}$ is a minimizer of $F$. 

\subsection{A property of $F$}

Suppose $\bm{v}$ is a minimizer of $F$ over $\Z^n$, and $\bm{x}\in\Z^n$ lies in the same coset as $\bm{v}$. Let $\bm{h}=\bm{v}-\bm{x}$. Of course, we would like to improve our current choice from $\bm{x}$ to $\bm{x}+\bm{h}$, but we do not know $\bm{h}$. We do know an upper bound $\Delta$ for $F(\bm{x})-F(\bm{v})$. In this subsection, we show a certain property that $\bm{h}$ satisfies, which helps us narrow down the search for $\bm{h}$ within a convex body $K_{\bm{x},\Delta}$. Looking ahead, our improvement algorithm will search for a lattice point (close to) $\bm{h}$ in this convex body using enumeration and sparsification techniques from \cite{DPV,DK}.

\begin{lemma}\label{lem:bounding fraction for ||^p}
    For $1<p<\infty$, there exists a constant $C_p>0$ such that for all $z\in\R$
    \begin{align}
        \frac{\abs{z+5}^p+\abs{z-5}^p-2\abs{z}^p}{\abs{z+1}^p+\abs{z-1}^p-2\abs{z}^p}\leq C_p \label{eqn:bounding fraction for ||^p}
    \end{align}
\end{lemma}
\begin{proof}
    For $p>1$, the function $f(z)=\abs{z}^p$ is doubly differentiable everywhere. So, for $z\to\infty$ and a constant $a$, by Taylor expansion, 
    $$f(z+a)+f(z-a)-2f(z) \to a^2f''(z) = a^2p(p-1)\abs{z}^{p-2}$$
    Thus 
    \begin{align*}
        \lim_{z\to\infty}\frac{\abs{z+5}^p+\abs{z-5}^p-2\abs{z}^p}{\abs{z+1}^p+\abs{z-1}^p-2\abs{z}^p} = 25
    \end{align*}
    Moreover, $\abs{z+1}^p+\abs{z-1}^p-2\abs{z}^p > 0$ for all $z\in\R$ by strict convexity of $f$. Hence, the LHS of \eqref{eqn:bounding fraction for ||^p} is bounded by some constant $C_p$ only depending on $p$.
\end{proof}

\begin{remark}
   Note that Lemma~\ref{lem:bounding fraction for ||^p} won't hold for $p=1$. Indeed, the denominator $\abs{z+1}+\abs{z-1}-2\abs{z}$ in this case is $0$ for $\abs{z}\geq 1$.
\end{remark}

\begin{lemma}\label{lem:h in 1/2 K}
    Let $\bm{v}\in\Z^n$ be a minimizer of $F$ over $\Z^n$, and let $\bm{x}$ be a vector such that $\bm{x}\equiv \bm{v} + 2\Z^n$. Let $\bm{h}=\bm{v}-\bm{x}$. Let $\Delta = F(\bm{x})-F(\bm{v})$. Then $F(\bm{x}+2\bm{h}),F(\bm{x}-2\bm{h})\leq F(\bm{x})+C_p\Delta$, where $C_p$ is the constant from Lemma~\ref{lem:bounding fraction for ||^p}.
\end{lemma}
\begin{proof}
    Firstly, note that $F$ is convex and is minimized over $\Z^n$ at $\bm{v}=\bm{x}+\bm{h}$. This means that for every $\bm{y}=\bm{x}+\alpha\bm{h}$ and $\bm{y}'=\bm{x}+\beta\bm{h}$ where $1\leq\alpha\leq\beta$, we have $F(\bm{y}')\geq F(\bm{y})$. Similarly for every $\bm{y}=\bm{x}+\alpha\bm{h}$ and $\bm{y}'=\bm{x}+\beta\bm{h}$ where $\alpha\leq\beta\leq 1$, we have $F(\bm{y})\geq F(\bm{y}')$. We shall be using this multiple times in the argument below. 
    
    Now, using $z=a/b$ for integers $a,b$ we obtain from Lemma~\ref{lem:bounding fraction for ||^p}:
    \begin{align}
        \abs{a+5b}^p + \abs{a-5b}^p - 2\abs{a}^p \leq C_p\left(\abs{a+b}^p + \abs{a-b}^p - 2\abs{a}^p\right) \label{eqn:C_p homogeneous}
    \end{align}
    Using \eqref{eqn:C_p homogeneous} for $a=\left(\bm{B}\left(\bm{x}+\bm{h}/2\right)-\bm{t}\right)_i$, $b=\left(\bm{B}\bm{h}/2\right)_i$ for each $i\in[m]$ (note that $\bm{h}/2\in\Z^n$) and summing all the equations, we obtain
    \begin{align}
        &F(\bm{x}+3\bm{h}) + F(\bm{x}-2\bm{h}) - 2F(\bm{x}+\bm{h}/2) \leq C_p\left(F(\bm{x}+\bm{h}) + F(\bm{x}) - 2F(\bm{x}+\bm{h}/2)\right) \\
        \Rightarrow &F(\bm{x}+3\bm{h}) + F(\bm{x}-2\bm{h}) - 2F(\bm{x}+\bm{h}/2) \leq C_p\left(F(\bm{x}) - F(\bm{x}+\bm{h})\right)\ \ (\text{using }F(\bm{x}+\bm{h}/2)\geq F(\bm{x}+\bm{h})) \\
        \Rightarrow &F(\bm{x}-2\bm{h}) + F(\bm{x}+3\bm{h}) - 2F(\bm{x}+\bm{h}/2) \leq C_p\Delta\label{eqn:intermediate} \\
        \Rightarrow &F(\bm{x}-2\bm{h}) + \left(F(\bm{x}+\bm{h}) - 2F(\bm{x}+\bm{h}/2)\right) \leq C_p\Delta\ \ (\text{using }F(\bm{x}+3\bm{h})\geq F(\bm{x}+\bm{h}))\\
        \Rightarrow &F(\bm{x}-2\bm{h}) - F(\bm{x}) \leq C_p\Delta\ \ \left(\text{using }F(\bm{x})+F(\bm{x}+\bm{h})\geq 2F(\bm{x}+\bm{h}/2) \text{ by convexity of }F\right)
    \end{align}

    Similarly, in \eqref{eqn:intermediate} we could have instead used $F(\bm{x}-2\bm{h})\geq F(\bm{x}+\bm{h})$ and again $F(\bm{x})+F(\bm{x}+\bm{h})\geq 2F(\bm{x}+\bm{h}/2) \text{ by convexity of }F$ to get
    \begin{align}
        \Rightarrow &F(\bm{x}+3\bm{h}) - F(\bm{x}) \leq C_p\Delta\\
        \Rightarrow &F(\bm{x}+2\bm{h}) - F(\bm{x}) \leq C_p\Delta\ \ (\text{using }F(\bm{x}+2\bm{h})\leq F(\bm{x}+3\bm{h}))\qedhere
    \end{align}
\end{proof}

\subsection{Choosing an improved vector}

For $\bm{x}\in\Z^n, \Delta\geq 0$, consider the symmetric convex body
\begin{align*}
    K_{\bm{x},\Delta} := \{\bm{w}\in\R^n: F(\bm{x}+\bm{w})\leq F(\bm{x})+C_p\Delta, F(\bm{x}-\bm{w})\leq F(\bm{x})+C_p\Delta\}
\end{align*}

From the above definition of $K_{\bm{x},\Delta}$, it can be seen that given $\bm{x},\Delta$, one can check membership of a point $\bm{w}$ in this body via $\poly\left(L\right)$ comparisons of the form $F(\bm{y})\leq F(\bm{y}')$, where $L$ is the complexity of storing the CVP instance $(\Bas,\bm{t})$, vectors $\bm{x},\bm{w}$ and $\Delta$.

In Lemma~\ref{lem:h in 1/2 K}, we showed that for a minimizer $\bm{v}$ of $F$ over $\Z^n$ such that $\bm{x}\equiv \bm{v}+2\Z^n$, $\bm{h}=\bm{v}-\bm{x}$, $\bm{h}\in (1/2)K_{\bm{x},\Delta}\cap 2\Z^n$. If we could enumerate all vectors in the set $(1/2)K_{\bm{x},\Delta}\cap 2\Z^n$, we could find $\bm{h}=\bm{w}$ with the least value of $F(\bm{x}+\bm{w})$, and we would be done. However, there may be more than $2^{O(n)}$ vectors in this set.

This is where we use the lattice sparsification and enumeration results of Dadush-Kun and Dadush-Peikert-Vempala. Their result helps us obtain a list of vectors in $(1/2)K_{\bm{x},\Delta}\cap 2\Z^n$ which is single exponentially bounded, and no point in $\frac{1}{2}K_{\bm{x},\Delta}\cap 2\Z^n$ is too far from this list.

\begin{lemma}[List of corrections]\label{lem:list}
For rational $0<\varepsilon<1/2$, there exists a deterministic algorithm that outputs a list $L_{\varepsilon}\subseteq K_{\bm{x},\Delta}\cap 2\Z^n$ such that 
\begin{itemize}
    \item for every $\bm{h}\in\tfrac12K_{\bm{x},\Delta}\cap 2\Z^n$ there exists $\bm{z}\in L_\varepsilon$ with $\bm{z}-\bm{h}\in\varepsilon K_{\bm{x},\Delta}$
    \item $\abs{L_\varepsilon}\leq (1+2/\varepsilon)^n2^{O(n)}$
\end{itemize} 
The runtime of the algorithm is at most $\abs{L_\varepsilon}$ times a polynomial in the input length, and the space complexity is $2^n$ times a polynomial in the input length.
\end{lemma}

\begin{proof}
    First we invoke Theorem~\ref{thm:lattice sparsification} with the convex body $K_{\bm{x},\Delta}$, tolerance parameter $\eta=\varepsilon$ and $\Lt=2\Z^n$ to obtain a sublattice $\Lt'$. For every $\bm{h}\in2\Z^n$, the first guarantee of the theorem gives us $\text{dist}_{K_{\bm{x},\Delta}}(\Lt',\bm{h})\le \varepsilon$, which means there is $\bm{z}\in\Lt'$ such that $\norm{\bm{z}-\bm{h}}_{K_{\bm{x},\Delta}}\le \varepsilon$, i.e. $\bm{z}-\bm{h}\in\varepsilon K_{\bm{x},\Delta}$. Further, if $\bm{h}\in\tfrac12K_{\bm{x},\Delta}$ as well, then $\bm{z}\in\tfrac12K_{\bm{x},\Delta}+\varepsilon K_{\bm{x},\Delta} \subseteq K_{\bm{x},\Delta}$ by convexity of $K_{\bm{x},\Delta}$ (and using $\varepsilon<1/2$). 
    
    We have shown that the required list of points within $\varepsilon$ translate of $K_{\bm{x},\Delta}$ of points in $\tfrac12K_{\bm{x},\Delta}\cap 2\Z^n$ is contained in $K_{\bm{x},\Delta}\cap \Lt' \subseteq K_{\bm{x},\Delta}\cap 2\Z^n$. It remains to enumerate this list and show that the list is bounded. For this, we invoke Theorem~\ref{thm:lattice enumeration} to obtain $S$ such that $$K_{\bm{x},\Delta}\cap\Lt' \subseteq S \subseteq (K_{\bm{x},\Delta}+\B_2^n)\cap\Lt'$$
    Since we can efficiently check membership in $K_{\bm{x},\Delta}$, we can truncate $S$ to obtain the list $L_\varepsilon = K_{\bm{x},\Delta}\cap\Lt'$. By Lemma~\ref{lem:bounding G}, (using $K = \varepsilon K_{\bm{x},\Delta}$ and $d=1/\varepsilon$) we get $$\abs{L_\varepsilon}\leq G(K_{\bm{x},\Delta},\Lt')\leq (1+2/\varepsilon)^n\abs{\varepsilon K_{\bm{x},\Delta}\cap\Lt'} \leq (1+2/\varepsilon)^n2^{O(n)}$$ where the latter inequality follows from the second guarantee of Theorem~\ref{thm:lattice sparsification}.  
\end{proof}

The $\texttt{IMPROVE}(\bm{x},\Delta)$ subroutine simply iterates over the list $L_\varepsilon$ for a suitable value of $\varepsilon$ and returns the vector corresponding to the minimum $F$ value.

\begin{algorithm}[H]
\begin{algorithmic}[1]
\label{alg:improve}
\caption{$\texttt{IMPROVE}(\bm{x},\Delta)$}
    \STATE $\varepsilon\gets \frac{1}{4(C_p+1)}$.
    \STATE Obtain $L_\varepsilon$ from Lemma~\ref{lem:list}.
    \STATE Obtain $\bm{z}:=\argmin_{\bm{w}\in L_\varepsilon}\{F(\bm{x}+\bm{w})\}$.
    \RETURN $\bm{x}+\bm{z}$.
\end{algorithmic}
\end{algorithm}

\begin{lemma}\label{lem:improve correctness}
    Let $\bm{v}$ minimize $F$ over $\Z^n$ and let $\bm{x}\in\Z^n$ satisfy $\bm{x}\equiv \bm{v}+2\Z^n$. Let $\Delta$ be a number satisfying $F(\bm{x})-F(\bm{v})\leq \Delta$. Then for $\bm{x}'\gets\texttt{IMPROVE}(\bm{x},\Delta)$ we have $F(\bm{x}')-F(\bm{v})\leq \Delta/2$.
\end{lemma}
\begin{proof}
    Let $\bm{h}=\bm{v}-\bm{x}$. By Lemma~\ref{lem:h in 1/2 K} we have $\bm{h}\in\frac{1}{2}K_{\bm{x},\Delta}\cap2\Z^n$. By Lemma~\ref{lem:list}, there exists a list $L_\varepsilon\subseteq K_{\bm{x},\Delta}\cap2\Z^n$ of size at most $(1+2/\varepsilon)^n2^{O(n)}$ and $\bm{z}\in L_\varepsilon$ such that $\bm{z}-\bm{h}\in \varepsilon K_{\bm{x},\Delta}$. With this, let us write $\bm{z}=\bm{h}+2\varepsilon\bm{w}$ for some $\bm{w}\in\frac{1}{2}K_{\bm{x},\Delta}$. 
    Then we have
    \begin{align}
        \bm{x}+\bm{z} &= \bm{x}+\bm{h}+2\varepsilon\bm{w}\\
        &= \bm{v}+2\varepsilon\bm{w}\\
        &= (1-2\varepsilon)\bm{v}+2\varepsilon(\bm{v}+\bm{w})\\
        \Rightarrow F(\bm{x}+\bm{z}) &\leq (1-2\varepsilon)F(\bm{v})+2\varepsilon F(\bm{v}+\bm{w})\ \ (\text{by convexity of }F)\label{eqn:convexity of F applied}
    \end{align}
    Now we have $\bm{v}+\bm{w} = \bm{x}+\bm{h}+\bm{w}$. Since both $\bm{h},\bm{w} \in \frac{1}{2}K_{\bm{x},\Delta}$, $\bm{h}+\bm{w}\in K_{\bm{x},\Delta}$ by convexity of $K_{\bm{x},\Delta}$. By definition of $K_{\bm{x},\Delta}$ we have $F(\bm{v}+\bm{w}) = F(\bm{x}+\bm{h}+\bm{w}) \leq F(\bm{x})+C_p\Delta$. Let us plug this in \eqref{eqn:convexity of F applied}:
    \begin{align}
        F(\bm{x}+\bm{z}) &\leq (1-2\varepsilon)F(\bm{v})+2\varepsilon\left(F(\bm{x})+C_p\Delta\right)\\
        &\leq (1-2\varepsilon)F(\bm{v})+2\varepsilon\left(F(\bm{v})+\Delta+C_p\Delta\right)\\
        &= F(\bm{v}) + 2\varepsilon(C_p+1)\Delta\\
        &= F(\bm{v}) + \frac{1}{2}\Delta\ \ (\text{for }\varepsilon\text{ chosen by $\texttt{IMPROVE}(\bm{x},\Delta)$})\qedhere
    \end{align}
\end{proof}

\subsection{Putting everything together}

\begin{theorem}[Exact CVP]\label{thm:main}
Let $p=a/b>1$ be a rational number where $a,b$ are integers, $\text{gcd}(a,b)=1$. For every $m\ge n\ge1$, every rational $m\times n$ basis $\Bas$ of rank $n$, and every rational target $\bm{t}\in\Q^m$, there is a deterministic algorithm solving CVP for $\Bas,\bm{t}$. Its running time is
\[
 2^{O_p(n)}\,b^{O(m)}\,\poly(L),
\]
where $L$ is the input size in bits. It uses $\left(2^n+b^{O(m)}\right)\poly(L)$ space. 

Moreover, when $p$ is an integer or when $m=n$, the running time is $2^{O_p(n)}\poly(L)$.
\end{theorem}
\begin{proof}
    We first argue correctness of Algorithm~\ref{alg:CVP}. Suppose the current coset $\bm{c}+2\Z^n$ contains a minimizer $\bm{v}$ of $F$ over $\Z^n$. Initially, $\Delta = F(\bm{c}) \geq F(\bm{c})-F(\bm{v})$. Assuming $F(\bm{x})-F(\bm{v})\leq\Delta$ in an iteration, we showed in Lemma~\ref{lem:improve correctness} that $\texttt{IMPROVE}(\bm{x},\Delta)$ outputs $\bm{x}'$ satisfying $F(\bm{x}')-F(\bm{v})\leq \Delta/2$. Finally, $\bm{B}, \bm{t}$ have integer entries and $p>1$, so any two $\bm{y},\bm{y}'\in\Z^n$ with distinct values of $F$ satisfy $\abs{F(\bm{y})-F(\bm{y}')}\geq 1$. Thus, if $\Delta<1$, $\bm{x}$ is a minimizer of $F$. 

    Let us now calculate the complexity of the algorithm. 
    The algorithm has $2^n$ iterations for each coset of $2\Z^n$ and for each coset $\bm{c}+2\Z^n$, the while loop terminates after $1+\floor{\log_2\left(F(c)\right)}$ iterations. Since $\bm{c}\in\{0,1\}^n$, $F(\bm{c})$ is a $0-1$ linear combinations of columns of $\Bas$ with $\bm{t}$ subtracted. Thus $F(\bm{c})\leq 1 + m((n+1)M)^{\ceil{p}}$ and $\log_2\left(F(c)\right)$ is polynomial in the input size. 
    In any iteration, the $\texttt{IMPROVE}(\bm{x},\Delta)$ uses the algorithms from \cite{DPV,DK} as per Lemma~\ref{lem:list} and uses $2^{O_p(n)}\poly(L)$ computations of $F$ and other arithmetic operations. For rational $p=a/b$, each comparison of the form $F(\bm{y})\leq F(\bm{y}')$ involves a signed sum of at most $2m$ rational powers. Lemma~\ref{lem:comparison} in Appendix~\ref{sec:comparison} determines its sign exactly in $b^{O(m)}\poly(L)$ bit operations on the query lengths. Thus the time per iteration is $2^{O_p(n)}b^{O(m)}\poly(L)$, and this is also the asymptotic time for Algorithm~\ref{alg:CVP} after multiplying this with the number of iterations. 
    Finally, the subroutines use $2^n\poly(L)$ space apart from comparisons of the form $F(\bm{y})\leq F(\bm{y}')$. These comparisons need at most $b^{O(m)}\poly(L)$ temporary bits. Streaming the list and processing branches sequentially give the stated space bound.
    
\end{proof}

\section*{AI Disclosure}

The idea was generated by ChatGPT-6 Astra. The authors have simplified the proofs and except Lemma~\ref{lem:comparison}, have written this draft humanly. The authors assume responsibility for all results. 

\printbibliography

\appendix

\section{Exact comparison of rational power sums}\label{sec:comparison}

\begin{lemma}[Exact sign of a power sum]\label{lem:comparison}
Let $p=a/b>1$ be a rational number where $a,b$ are integers, $\text{gcd}(a,b)=1$. Given $u_1,\ldots,u_k,\gamma\in\Q$
and signs $\sigma_i\in\{-1,1\}$ of total binary length $s$, one can
determine whether $\sum_{i=1}^k\sigma_i|u_i|^p-\gamma$ is negative,
zero, or positive in $b^{O(k)}\poly(s)$ bit operations.
\end{lemma}

\begin{proof}
For $b=1$, evaluate the expression by rational arithmetic. Otherwise,
let $Q$ be the product of all input denominators. The numbers
$A_i=(Q^b|u_i|)^a$ and $c=Q^a\gamma$ are integers.
Multiplication by $Q^a>0$ reduces the problem to finding the sign of
\[
 \beta=\sum_{i=1}^k\sigma_i r_i-c,\qquad r_i=A_i^{1/b}\ge0.
\]
We first bound how close a nonzero $\beta$ can be to zero. Consider the
$D=b^k$ formal monomials $Y_1^{e_1}\cdots Y_k^{e_k}$ with
$0\le e_i<b$. On this basis, multiplication by $Y_i$, followed by
the substitution $Y_i^b=A_i$ whenever the exponent reaches $b$, is
represented by an integer matrix $T_i$. Each column has at most one
nonzero entry, equal to $1$ or $A_i$.

Let $v$ be the row of values of these monomials at
$(Y_1,\ldots,Y_k)=(r_1,\ldots,r_k)$. It is nonzero since the constant
monomial has value $1$, and $vT_i=r_i v$ since $r_i^b=A_i$. Hence
$\beta$ is an eigenvalue of $T=\sum_i\sigma_iT_i-cI$.
Its characteristic polynomial is monic, has integer coefficients and
has degree $D$. Every root has absolute value less than
$M=2+|c|+\sum_i(1+A_i)$, since this bounds the maximum absolute column
sum of $T$. After dividing out all powers of $X$ from this polynomial,
the absolute value of the product of its remaining roots equals that
of a nonzero integer constant term and is therefore at least $1$. Thus
\[
 \beta\ne0\quad\Longrightarrow\quad |\beta|\ge M^{-(D-1)} .
\]

Set $N=(D-1)\lceil\log_2 M\rceil+2$. Approximate each $r_i$ by
bisecting $[0,1+A_i]$, comparing the $b$th power of a rational midpoint
with $A_i$, until the total error in the sum is less than $2^{-N}$.
If the approximate sum minus $c$ has magnitude below $2\cdot2^{-N}$,
then $\beta=0$. Otherwise its sign is the sign of $\beta$, since every
nonzero value has magnitude at least $4\cdot2^{-N}$. Only the degree
bound and $M$ enter this computation. The matrices need never be built.
As $\log M$ is polynomial in $s$ and $p$ is fixed, bisection to this
precision costs $b^{O(k)}\poly(s)$ bit operations.
\end{proof}

\end{document}